\documentclass[twocolumn,aps,prl,10pt,superscriptaddress,longbibliography]{revtex4-2}
\usepackage{amsmath}

\usepackage{graphicx}
\usepackage{dcolumn}
\usepackage{bm}
\usepackage[colorlinks,linkcolor=blue,urlcolor=blue,citecolor=blue]{hyperref}

\usepackage{tikz}
\usepackage{tikz-3dplot}
\usetikzlibrary{calc,arrows.meta}

\usepackage{xcolor}
\usepackage[]{changes}

\begin{document}

\title{Scattering Sequence Entropy Reveals Hydrodynamic Phonon Transport}

\author{Shixian Liu}
\email{lyu@bmstu.ru}
\affiliation{Department of Thermophysics, Bauman Moscow State Technical University, Moscow 105005, Russia}

\author{Yu He}
\affiliation{College of Science, National University of Defense Technology, Changsha 410073, China}

\author{Fei Yin}
\affiliation{Department of Thermophysics, Bauman Moscow State Technical University, Moscow 105005, Russia}

\author{Linfeng Yu}
%\email{linfengyu@nuaa.edu.cn}
\affiliation{State Key Laboratory of Mechanics and Control for Mechanical Structures, College of Aerospace Engineering, Nanjing University of Aeronautics and Astronautics, Nanjing 210016, China}

\author{Bin Liu}
\affiliation{Key Laboratory for Thermal Science and Power Engineering of Ministry of Education, Department of Engineering Mechanics, Tsinghua University, Beijing 100084, China}

\author{Tianhao Li}
\affiliation{College of Science, National University of Defense Technology, Changsha 410073, China}
\affiliation{School of Energy and Power Engineering, Huazhong University of Science and Technology, Wuhan, 430074, China}

\author{Ke Chen}
\affiliation{Center for Neutron Science and Technology, Guangdong Provincial Key Laboratory of Magnetoelectric Physics and Devices, State Key Laboratory of Optoelectronic Materials and Technologies, School of Physics, Sun Yat-sen University, Guangzhou 510275, China}

\author{Alexander G. Kvashnin}
\affiliation{Skolkovo Institute of Science and Technology, Moscow 121205, Russia}

\author{Alexander A. Barinov}
\email{barinov@bmstu.ru}
\affiliation{Department of Thermophysics, Bauman Moscow State Technical University, Moscow 105005, Russia}

\author{Nuo Yang}
\email{nuo@nudt.edu.cn}
\affiliation{College of Science, National University of Defense Technology, Changsha 410073, China}

\date{\today}

\begin{abstract}
The predominance of momentum-conserving Normal processes is widely regarded as a signature of hydrodynamic phonon transport. However, we show that a high N-process fraction does not necessarily indicate strong collective phonon transport. Graphene at 200~K and boron arsenide at 150~K exhibit similar N-process fractions but markedly different relative conductivity differences and transient thermal responses. To understand this discrepancy, we analyze scattering sequences using first-principles mode-resolved scattering probabilities in graphene, Si, 3C-SiC, and BAs. 
The N-sequence length characterizes the persistence of consecutive N processes, while scattering sequence entropy quantifies the uncertainty of N/U scattering along phonon trajectories. Graphene exhibits long N sequences, low scattering sequence entropy, a large relative conductivity difference between the full LBTE and RTA, and a pronounced second-sound-like transient response. In contrast, BAs exhibits more frequent U-process interruptions and a weaker collective response despite its high N-process fraction. Across the materials studied, scattering predictability exhibits a clearer correspondence with the relative conductivity difference than the N-process fraction. 
These findings reveal the importance of scattering-sequence organization in characterizing hydrodynamic phonon transport.
\end{abstract}

\maketitle

\section{Introduction}

Hydrodynamic phonon transport is characterized by collective phonon motion that can emerge from frequent momentum-conserving Normal (N) processes. In this regime, heat transport can deviate from conventional Fourier diffusion and exhibit collective phenomena such as Poiseuille flow and second sound~\cite{chen_non-fourier_2021,guyer_thermal_1966,guo_phonon_2015,huberman_observation_2019,xie_room-temperature_2026,quan_nonlocal_2026}. Understanding and controlling such collective transport is important for nanoscale thermal management~\cite{rezgui_phonon_2023,beardo_nanoscale_2025,beardo_phonon_2026,ding_multiobjective_2026}, and offers opportunities for thermal rectification~\cite{li_colloquium_2012,huang_graphite_2024,wu_fundamental_2026,liu_crossover_2026}. More broadly, advances in controlling phonon transport are relevant to thermoelectric energy conversion \cite{snyder_complex_2008,maldovan_sound_2013} and quantum technologies~\cite{satzinger_quantum_2018,
bienfait_phonon-mediated_2019}.

Evidence for hydrodynamic phonon transport has been reported in a growing range of crystalline materials and low-dimensional systems.
Poiseuille flow has been observed in graphite~\cite{machida_phonon_2020,huang_observation_2023} and black phosphorus~\cite{machida_observation_2018}, while recent experiments in SrTiO$_3$ have revealed the suppression of phonon hydrodynamics by domain-wall scattering~\cite{guo_domain-wall-driven_2026}. Second sound has been observed in graphite~\cite{huberman_observation_2019,ding_observation_2022,xie_room-temperature_2026} and theoretically investigated in graphene~\cite{cepellotti_phonon_2015,lee_hydrodynamic_2015,jiang_how_2022,margolles_thermal_2026}.
Anomalous thermal conductivity in low-dimensional nanostructures has also been linked to hydrodynamic phonon transport~\cite{liang_abnormal_2022,sun_origin_2025,xu_critical_2025,liang_probing_2025}. 
Recent studies have also shown that edge engineering can weaken collective phonon transport in graphene nanoribbons~\cite{yin_cove-edge-induced_2027}. Hydrodynamic phonon flow has also been exploited to produce directional heat rectification in graphite-based thermal Tesla valves~\cite{huang_graphite_2024,wu_fundamental_2026}. These advances highlight the need to understand the microscopic scattering dynamics underlying hydrodynamic phonon transport.

Hydrodynamic phonon transport is commonly associated with the competition between N processes and resistive Umklapp (U) processes. The N-process fraction is defined as the proportion of N processes among all N and U processes. It is commonly used to assess N-scattering dominance and its relation to hydrodynamic behavior~\cite{cepellotti_phonon_2015,lee_hydrodynamic_2015,ding_phonon_2018,liao_hydrodynamic_2020,qian_phonon-engineered_2021,ghosh_phonon_2022,markov_hydrodynamic_2018}.

However, the N-process fraction is a rate-based quantity: it measures how frequently N processes occur relative to U processes, but does not specify how these processes are organized along phonon scattering trajectories. Consequently, systems with comparable N-process fractions can nevertheless exhibit markedly different hydrodynamic responses. Existing descriptions capture hydrodynamic phonon transport at the ensemble or mode-space level~\cite{callaway_model_1959,allen_improved_2013,ma_examining_2014,omini_iterative_1995,omini_beyond_1996,chaput_direct_2013,li_shengbte_2014,togo_first-principles_2023,cepellotti_thermal_2016}, but do not directly characterize the sequential organization of N and U processes along individual phonon scattering trajectories.

Entropy provides a general measure of uncertainty and organization in statistical systems ~\cite{wehrl1978general,pachter2024entropy}. Representative examples include Boltzmann entropy~\cite{boltzmann1877beziehung}, Shannon entropy~\cite{shannon1948mathematical,jaynes1957information,lesne2014shannon,jurgens_shannon_2021}, and vibrational entropy~\cite{vandewalle2002effect}. 
Successive phonon scattering events form a binary N/U sequence, analogous to a 0/1 sequence in information theory. Shannon entropy can therefore be used to characterize the statistical properties of N/U scattering sequence.

In this work, we analyze the organization of N/U scattering sequences constructed from first-principles mode-resolved scattering probabilities. Our results show that the N-process fraction alone does not fully characterize hydrodynamic phonon transport. We introduce scattering sequence entropy as a microscopic descriptor of scattering-type uncertainty along phonon trajectories. Its complementary measure, scattering predictability, exhibits a stronger correspondence with the relative conductivity difference between the LBTE and RTA than the N-process fraction. These findings establish a connection between microscopic scattering statistics and macroscopic signatures of collective phonon transport.

\section{Methods}

The lattice thermal transport properties of silicon (Si), cubic silicon carbide (3C-SiC), graphene, and boron arsenide (BAs) were calculated using the NEP-kappa workflow~\cite{yin_accelerated_2026,liu2026nepkappa}. Three-phonon calculations employed phono3py~\cite{togo_first-principles_2023}, while combined three- and four-phonon calculations for BAs used ShengBTE~\cite{li_shengbte_2014} and FourPhonon~\cite{han_fourphonon_2022}.
The wave-vector mesh convergence of the calculated lattice thermal conductivity for all four materials is presented in Fig.~S1 of the Supplemental Material (SM).

The thermal conductivities in the relaxation time approximation (RTA) and the full linearized Boltzmann transport equation (LBTE) are
\begin{align}
\kappa_{\mathrm{RTA}}
&=
\frac{1}{dN_qV_0}
\sum_{\lambda}
C_{\lambda}
|\mathbf{v}_{\lambda}|^2
\tau_{\lambda},
\label{eq:kappa_rta}\\
\kappa_{\mathrm{LBTE}}
&=
\frac{1}{dN_qV_0}
\sum_{\lambda}
C_{\lambda}
\mathbf{v}_{\lambda}\cdot\mathbf{F}_{\lambda},
\label{eq:kappa_lbte}
\end{align}
where $\lambda=(\mathbf q,s)$ labels a phonon mode with wave vector $\mathbf q$ and branch index $s$. \(C_\lambda\), \(\mathbf{v}_\lambda\), $\tau_\lambda$, and \(\mathbf{F}_\lambda\) are the modal heat capacity, group velocity, relaxation time, and generalized mean-free-displacement vector~\cite{li_shengbte_2014}, respectively. 
In the RTA, $\mathbf{F}_\lambda^{\mathrm{RTA}}=\mathbf{v}_\lambda\tau_\lambda$, whereas in the full LBTE, $\mathbf{F}_\lambda$ need not be parallel to the group velocity.
Here, \(d=3\) for Si, SiC and BAs and \(d=2\) for in-plane graphene transport, \(N_q\) is the number of wave vectors in the full Brillouin-zone mesh, and \(V_0\) is the volume of primitive cell. An effective thickness of \(3.35\,\text{\AA}\) is used for graphene.

For the three-phonon calculations, the full LBTE was solved using the Moore--Penrose pseudoinverse of the symmetrized collision matrix~\cite{chaput_direct_2013,togo_first-principles_2023}, while the combined three- and four-phonon BAs calculations employed an iterative LBTE solution~\cite{han_fourphonon_2022}. 

The relative thermal conductivity difference between the LBTE and RTA provides an indicator of collective contributions associated with phonon hydrodynamics~\cite{jiang_how_2022,duan_hydrodynamically_2022,sjakste_occurrence_2024,malviya_indicators_2026}:
\begin{equation}
\eta
=
\frac{
\kappa_{\mathrm{LBTE}}
-
\kappa_{\mathrm{RTA}}
}{
\kappa_{\mathrm{LBTE}}
}.
\label{eq:eta}
\end{equation}
Here, $\eta=0$ corresponds to the RTA limit, while larger values indicate stronger collective contributions to thermal conductivity.

A commonly used microscopic criterion for hydrodynamic phonon transport is the predominance of N processes over U processes~\cite{cepellotti_phonon_2015,lee_hydrodynamic_2015,ding_phonon_2018,liao_hydrodynamic_2020,qian_phonon-engineered_2021,ghosh_phonon_2022,markov_hydrodynamic_2018}. Following this rate-based picture, we define the N-process fraction as
\begin{equation}
\phi_{\mathrm N}
=
\frac{\overline{\Gamma}_{\mathrm N}}
{\overline{\Gamma}_{\mathrm N}+\overline{\Gamma}_{\mathrm U}},
\label{eq:phi_n}
\end{equation}
where
\[
\overline{\Gamma}_{i}
=
\frac{\sum_{\lambda} C_{\lambda}\Gamma_{i,\lambda}}
{\sum_{\lambda} C_{\lambda}},
\qquad i=\mathrm N,\mathrm U,
\]
is the heat-capacity-weighted average scattering rate~\cite{cepellotti_phonon_2015,ghosh_phonon_2022,markov_hydrodynamic_2018}. A larger $\phi_{\mathrm N}$ indicates stronger N processes dominance relative to U processes.

\section{Results and Discussion}

\begin{figure}[htbp]
    \centering
    \includegraphics[width=\linewidth]{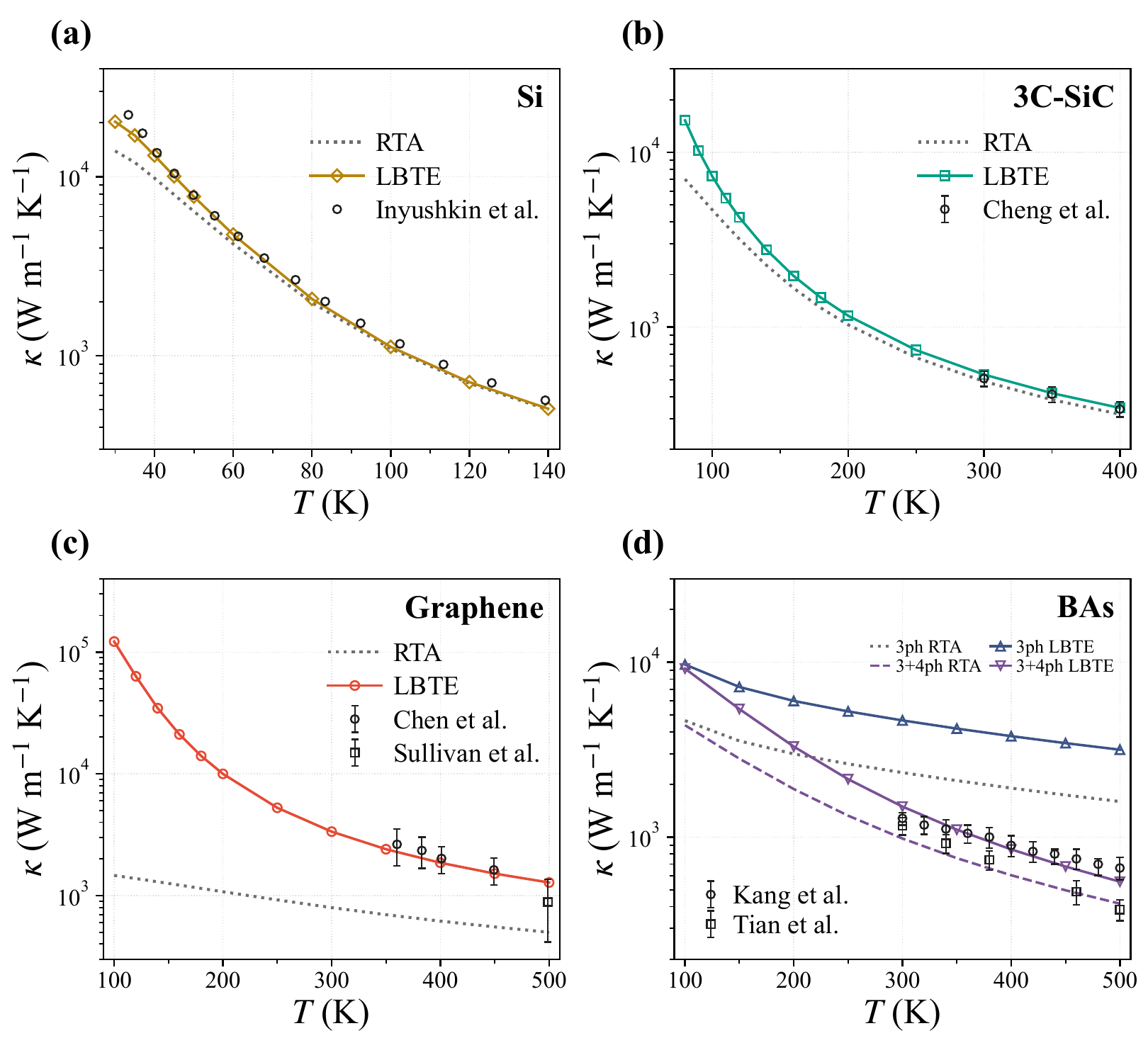}
    \caption{\textbf{Thermal conductivities from RTA and LBTE calculations.} (a) Si, (b) 3C-SiC, (c) graphene, and (d) BAs. Calculations include three-phonon scattering, with additional three- and four-phonon results shown for BAs. Experimental data are from Inyushkin et al. for Si~\cite{inyushkin_isotope_2004}, Cheng et al. for SiC~\cite{cheng_high_2022}, Chen and Sullivan et al. for graphene~\cite{chen_raman_2011,sullivan_optical_2017}, and Kang and Tian et al. for BAs~\cite{kang_bas_2018,tian_bas_2018}.}
    \label{fig:thermal}
\end{figure}

The four materials exhibit markedly different deviations from the RTA. Figure~\ref{fig:thermal} compares \(\kappa_{\mathrm{LBTE}}\) and \(\kappa_{\mathrm{RTA}}\) for Si, 3C-SiC, graphene and BAs. For Si and 3C-SiC [Figs.~\ref{fig:thermal}(a) and~\ref{fig:thermal}(b)], $\kappa_{\mathrm{LBTE}}$ exceeds $\kappa_{\mathrm{RTA}}$ at low temperatures, but the difference is relatively small and decreases with increasing temperature. In graphene [Fig.~\ref{fig:thermal}(c)], \(\kappa_{\mathrm{LBTE}}\) substantially exceeds \(\kappa_{\mathrm{RTA}}\), particularly at low temperatures, indicating a pronounced contribution from collective phonon transport. For BAs [Fig.~\ref{fig:thermal}(d)], the three-phonon calculations predict high thermal conductivity. The restricted three-phonon scattering phase space makes four-phonon scattering particularly important in BAs~\cite{han_fourphonon_2022}. Including four-phonon scattering significantly reduces the predicted thermal conductivity and modifies the LBTE--RTA difference.

\begin{figure}[htbp]
    \centering
    \includegraphics[width=\linewidth]{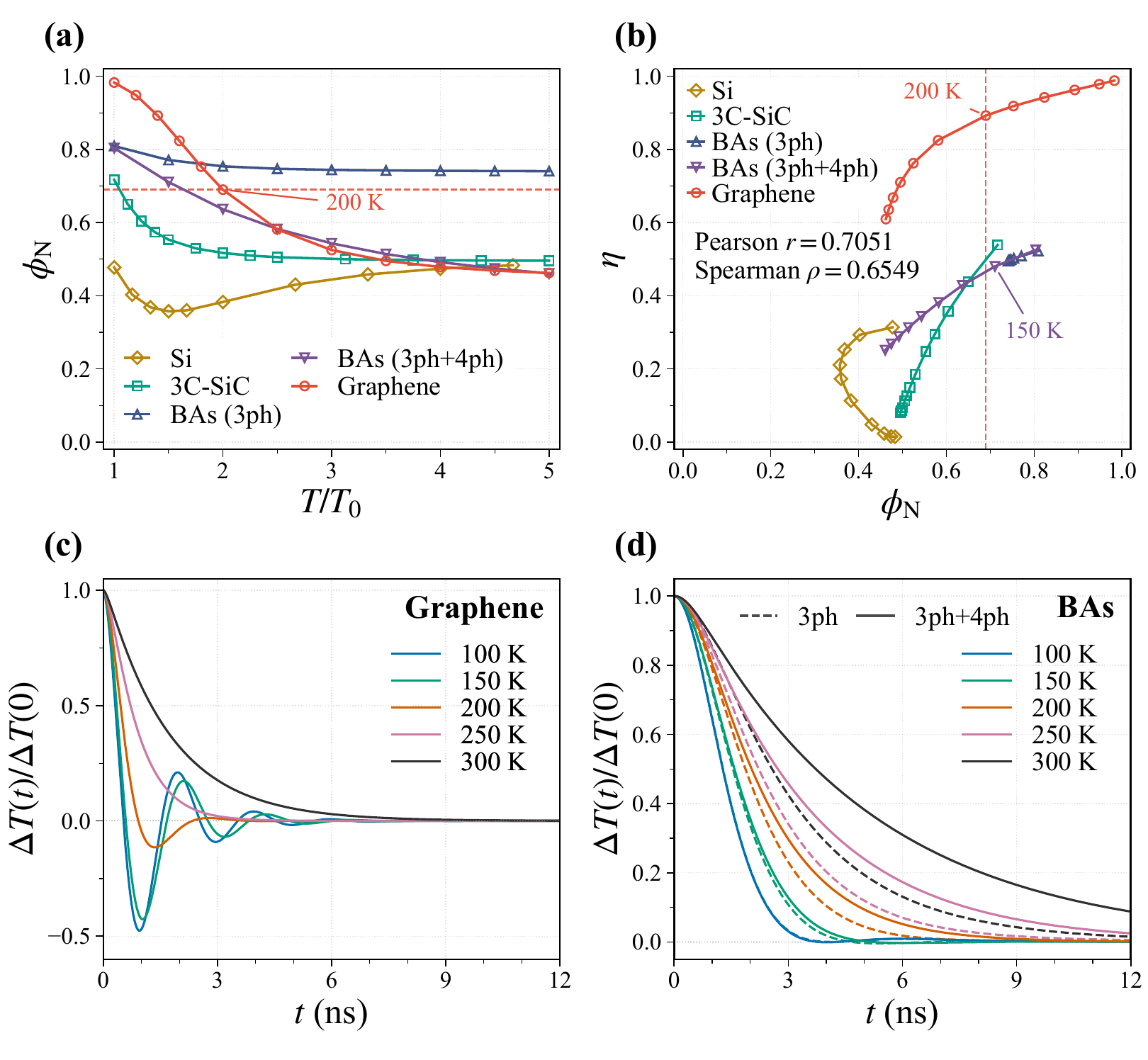}
    \caption{\textbf{Scattering criteria and transient thermal grating responses.} (a) N-process fraction \(\phi_{\mathrm N}\) versus normalized temperature \(T/T_0\), with \(T_0=30\), 80, 100, and 100~K for Si, SiC, graphene, and BAs, respectively. (b) Relative conductivity difference \(\eta\) versus \(\phi_{\mathrm N}\). Red dashed lines in (a,b) mark graphene at 200~K. Pearson ($r$) and Spearman ($\rho$) correlation coefficients are indicated. (c,d) Normalized CSA-BTE transient thermal grating responses~\cite{qian_api_2025} for graphene and BAs at a \(10\,\mu\mathrm{m}\) period and 100--300~K in 50~K steps. Dashed and solid curves in (d) denote 3ph and 3ph+4ph scattering, respectively.}
    \label{fig:ttg}
\end{figure}

The N-process fraction does not fully characterize collective phonon transport. Figure~\ref{fig:ttg}(a) shows the temperature dependence of $\phi_{\mathrm N}$ for the four materials. In general, $\phi_{\mathrm N}$ decreases with increasing temperature, although Si exhibits a nonmonotonic trend. Figure~\ref{fig:ttg}(b) compares $\phi_{\mathrm N}$ with the relative conductivity difference $\eta$. No unique relationship is observed between these quantities. In particular, BAs retains a high N-process fraction in the three-phonon calculations and at low temperatures even when four-phonon scattering is included, yet exhibits a much smaller $\eta$ than graphene. 

The transient thermal grating (TTG) responses provide further evidence of these differences.
Figures~\ref{fig:ttg}(c) and \ref{fig:ttg}(d) show the temperature responses of graphene and BAs, respectively. Graphene exhibits sign-reversing temperature oscillations at 100, 150, and 200~K, characteristic of second-sound-like transport~\cite{cepellotti_phonon_2015,lee_hydrodynamic_2015,margolles_thermal_2026}. These oscillations weaken with increasing temperature and are no longer evident at 250 and 300~K. In contrast, BAs exhibits an approximately monotonic thermal decay, without pronounced oscillations, under both three-phonon and combined three- and four-phonon scattering.
The steady-state conductivity difference and transient response thus provide complementary signatures of collective phonon transport.

A particularly clear contrast is found between graphene at 200 K and BAs at 150 K. Both exhibit similar N-process fractions of approximately 0.7 [Fig.~\ref{fig:ttg}(a)], with three- and four-phonon scattering included for BAs. However, graphene exhibits a much larger relative conductivity difference (\(\eta\approx0.9\)) than BAs (\(\eta\approx0.4\)) [Fig.~\ref{fig:ttg}(b)]. Their TTG responses also differ markedly: graphene shows sign-reversing temperature oscillations, whereas BAs exhibits no comparable oscillations [Figs.~\ref{fig:ttg}(c) and \ref{fig:ttg}(d)]. The corresponding TTG responses of Si and 3C-SiC, together with additional temperature- and grating-period-dependent results, are presented in Fig.~S2 of the SM.

\begin{figure*}[htbp]
    \centering
    \includegraphics[width=0.75\linewidth]{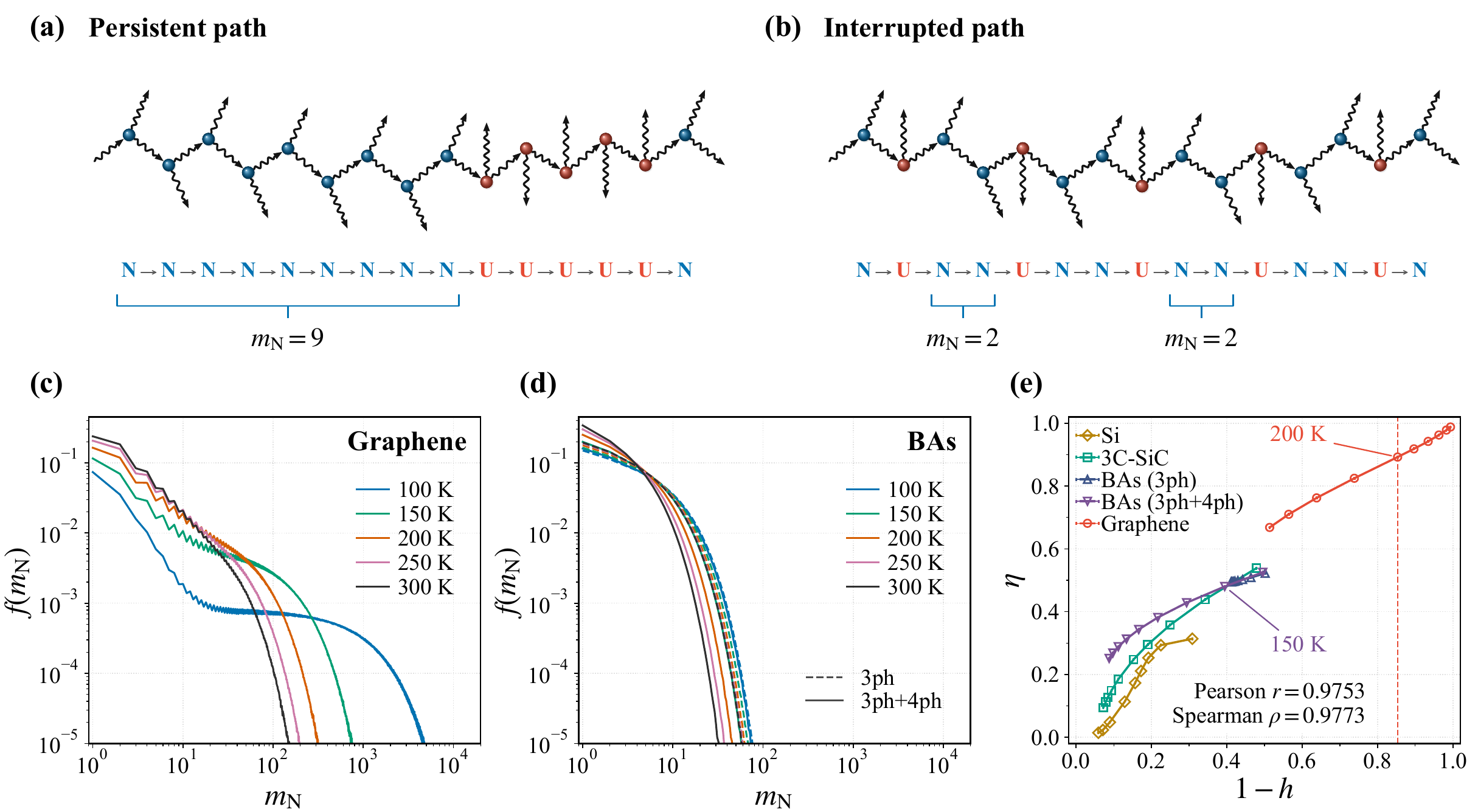}
    \caption{\textbf{N-scattering persistence and scattering sequence entropy.} (a),(b) Persistent and interrupted N/U scattering paths; blue and red nodes denote N and U events, respectively. (c),(d) N-sequence-length distributions for graphene and BAs at 100--300~K. Dashed and solid curves in (d) denote 3ph and 3ph+4ph results. (e) Relative conductivity difference $\eta$ as a function of scattering predictability $1-h$. Pearson ($r$) and Spearman ($\rho$) correlation coefficients are indicated. The red dashed line marks graphene at 200~K.}
    \label{fig:sequence}
\end{figure*}

The N-process fraction \(\phi_{\mathrm N}\) does not capture the sequential organization of N and U processes. As illustrated in Figs.~\ref{fig:sequence}(a) and \ref{fig:sequence}(b), sequences with similar N-process fractions may contain long consecutive N sequences or frequent interruptions by U processes. This motivates examining the persistence of consecutive N processes along phonon scattering trajectories.
The N-sequence length \(m_{\mathrm N}\) quantifies the persistence of consecutive N processes. It is defined as the number of consecutive N processes between two successive U processes, represented by \(U\!-\!N^{m_{\mathrm N}}\!-\!U\). A larger \(m_{\mathrm N}\) indicates a longer uninterrupted sequence of momentum-conserving N scattering.

The N-sequence-length distribution $f(m_{\mathrm N})$ reveals distinct N-scattering persistence in graphene and BAs.
Here, $f(m_{\mathrm N})$ denotes the probability of observing an N sequence of length $m_{\mathrm N}$. Figures~\ref{fig:sequence}(c) and \ref{fig:sequence}(d) show the distributions for graphene and BAs, respectively.
Graphene exhibits broad distributions with pronounced long-$m_{\mathrm N}$ tails, particularly at low temperatures.
In contrast, BAs shows a much lower probability of long N sequences, indicating more frequent interruptions by U processes.
These results indicate that N-process persistence can differ markedly even in materials with substantial N-process fractions. However, $f(m_{\mathrm N})$ does not provide a single scalar measure for comparing N/U scattering statistics across materials and temperatures.

To characterize the uncertainty of N/U scattering along phonon trajectories, we introduce scattering sequence entropy. A phonon trajectory consists of successive Normal (N) and Umklapp (U) scattering events. Scattering sequence entropy quantifies the average uncertainty in the scattering type along such a trajectory, taking into account the phonon modes visited at successive events. For a sampled trajectory, let $\lambda_i$ denote the phonon mode occupied immediately before the $i$-th scattering event. The conditional probabilities of N and U scattering are given by
\begin{equation}
p_{\mathrm N,i}=\frac{\Gamma_{\mathrm N,\lambda_i}}{\Gamma_{\mathrm N,\lambda_i}+\Gamma_{\mathrm U,\lambda_i}},
\qquad
p_{\mathrm U,i}=\frac{\Gamma_{\mathrm U,\lambda_i}}{\Gamma_{\mathrm N,\lambda_i}+\Gamma_{\mathrm U,\lambda_i}}.
\end{equation}
Under ergodic sampling, scattering sequence entropy is defined as the long-trajectory average of the binary Shannon entropy associated with each scattering event:
\begin{equation}
h=-\lim_{L\to\infty}\frac{1}{L}\sum_{i=1}^{L}\left[p_{\mathrm N,i}\log_2p_{\mathrm N,i}+p_{\mathrm U,i}\log_2p_{\mathrm U,i}\right].
\label{eq:entropy_rate}
\end{equation}
Here, $L$ is the number of scattering events, and $h$ is expressed in bits per event. A smaller $h$ indicates greater predictability of the scattering type along the sampled trajectory.

The complementary quantity $1-h$, termed scattering predictability, quantifies the degree of certainty in N/U scattering along phonon trajectories. A larger value indicates a stronger preference for either N or U scattering in the sampled modes. Numerically, $h$ was estimated by averaging over 3000 independent phonon trajectories, each containing $L=1000$ scattering events. The estimated entropy rate converges with increasing trajectory length and is effectively converged at $L=1000$, as demonstrated in Fig.~S3 of the SM. We therefore use $L=1000$ to evaluate $1-h$ and compare it with the relative conductivity difference $\eta$.

The scattering predictability $1-h$ exhibits a stronger correlation with the relative conductivity difference $\eta$ than the N-process fraction. As shown in Figs.~\ref{fig:ttg}(b) and \ref{fig:sequence}(e), the Pearson and Spearman correlation coefficients increase from $r=0.7051$ and $\rho=0.6549$ for $\phi_{\mathrm N}$ to $r=0.9753$ and $\rho=0.9773$ for $1-h$, respectively. This stronger correlation is observed across the materials and temperatures studied. In particular, graphene at 200~K and BAs at 150~K exhibit similar N-process fractions but markedly different scattering predictabilities and relative conductivity differences. Graphene shows higher scattering predictability, longer consecutive N-scattering sequences, and a substantially larger $\eta$, whereas BAs exhibits lower predictability, more frequent interruptions by U processes, and a weaker collective transport response.

\section{Conclusions}

In conclusion, we show that hydrodynamic phonon transport cannot be characterized solely by the predominance of N processes. Materials with similar N-process fractions can exhibit markedly different relative conductivity differences and transient thermal responses. Analysis of phonon scattering trajectories reveals that longer consecutive N-scattering sequences are associated with stronger collective transport, whereas frequent interruptions by U processes accompany weaker collective behavior. Scattering sequence entropy $h$ quantifies the uncertainty of N/U scattering along these trajectories, while its complement, scattering predictability $1-h$, exhibits a clearer correspondence with the relative conductivity difference $\eta$ than the N-process fraction. Together, N-sequence length and scattering predictability provide complementary microscopic descriptors of collective phonon transport beyond conventional rate-based criteria.

\begin{acknowledgments}
\vspace{1em}
This work was supported by Innovation Research Foundation of National University of Defense Technology (Innovation Research Foundation of NUDT), National Natural Science Foundation of China (Grant No.12602172) and the High-performance Computational Center at NUAA.
S. Liu and F. Yin gratefully acknowledge financial support from the China Scholarship Council (No. 202308090243 for S. Liu and No. 202408090635 for F. Yin).

\end{acknowledgments}

\bibliography{myref}

\end{document}